\documentclass[11pt,a4paper]{article}
\usepackage[a4paper,hmargin=25mm,textheight=660pt,centering]{geometry}
\usepackage{amsmath,amssymb,amsthm,mathrsfs,bm}
\usepackage{natbib,graphicx,setspace,lscape,longtable}
\usepackage{rotating,float,ragged2e,threeparttable,multirow,subfigure}
\usepackage{booktabs,array,siunitx}
\usepackage[normalem]{ulem}
\usepackage[shortlabels]{enumitem}
\usepackage{algorithm}
\usepackage[noend]{algpseudocode}
\usepackage{indentfirst,titlesec}
\usepackage[dvipsnames]{xcolor}
\usepackage[hyphens]{url}
\usepackage{caption}
\usepackage[unicode,colorlinks=true,linkcolor=MidnightBlue,citecolor=MidnightBlue,urlcolor=MidnightBlue]{hyperref}
\hypersetup{pdfauthor={Yuan Gao; Feng Li; Xuening Zhu; Hansheng Wang},pdfcreator={LaTeX},
  pdftitle={Vector Autoregression with Attention for High-Dimensional Time-Series}}

\bibpunct{(}{)}{;}{a}{,}{,}

\newtheorem{theorem}{Theorem}

\newtheorem{proposition}{Proposition}

\allowdisplaybreaks
\titleformat{\section}{\normalfont\large\bfseries}{\thesection}{0.7em}{}
\titleformat{\subsection}{\normalfont\normalsize\bfseries}{\thesubsection}{0.7em}{}
\numberwithin{equation}{section}
\newcommand{\toprob}{\xrightarrow{~\textup{p}~}} \newcommand{\tod}{\xrightarrow{~\textup{d}~}}

\DeclareMathOperator*{\var}{var}
\DeclareMathOperator*{\cov}{cov}
\DeclareMathOperator*{\diag}{diag}

\def\zero{{\bf 0}}
\def\ve{\varepsilon}

\def\wt{\widetilde}
\def\wh{\widehat}

\def\RMSE{\textup{RMSE}}

\def\balpha{\bm \alpha}
\def\bbeta{\bm \beta}

\def\bxi{\bm \xi}
\def\bmu{\bm \mu}

\def\bsigma{\bm \sigma}
\def\bSigma{\bm \Sigma}
\def\btheta{\bm \theta}

\def\bve{\bm \varepsilon}

\def\be{{\mathbf e}}

\def\bu{{\mathbf u}}
\def\bv{{\mathbf v}}

\def\by{{\mathbf y}}

\def\bA{{\mathbf A}}

\def\bE{{\mathbf E}}
\def\bG{{\mathbf G}}
\def\bH{{\mathbf H}}
\def\bI{{\mathbf I}}
\def\bJ{{\mathbf J}}
\def\bK{{\mathbf K}}

\def\bV{{\mathbf V}}
\def\bW{{\mathbf W}}
\def\bX{{\mathbf X}}
\def\bY{{\mathbf Y}}
\def\bZ{{\mathbf Z}}

\def\mE{\mathcal E}

\def\mI{\mathcal I}

\def\mN{\mathcal N}

\def\E{\mathbb E}

\def\R{\mathbb R}

\begin{document}
\begin{center}
\renewcommand{\thefootnote}{\fnsymbol{footnote}}
{\LARGE\bfseries Vector Autoregression with Attention\\[3pt]
for High-Dimensional Time-Series\par}
\medskip
{\large Yuan Gao$^{1}$, Feng Li$^{2}$\footnote{Corresponding author: Feng Li, Guanghua School of Management, Peking University, Beijing 100871, China. Email: \href{mailto:feng.li@gsm.pku.edu.cn}{feng.li@gsm.pku.edu.cn}.}, Xuening Zhu$^{3}$ and Hansheng Wang$^{2}$\par}
\smallskip
{\small
$^{1}$School of Statistics and Data Science,\\
Shanghai University of International Business and Economics\\
$^{2}$Guanghua School of Management, Peking University\\
$^{3}$School of Management, Fudan University\par}
\end{center}

\begin{abstract}
High-dimensional time-series often exhibit complex cross-component dependence, yet a reliable network describing such dependence is not always available.
We propose a vector autoregression model with attention that uses observed component characteristics to model cross-component interactions.
The model combines component-specific autoregression with an attention-weighted lag constructed from feature similarities.
This allows information sharing across series without requiring a prespecified network or estimating an unrestricted coefficient matrix.
We establish strict stationarity and develop quasi-maximum likelihood theory under non-Gaussian innovations, revealing different convergence rates for the shared attention parameter and component-specific parameters.
For panels with many more series than observations, we develop a two-stage estimator using a subsampled concentrated quasi-likelihood to estimate the attention parameter.
Subsampling reduces repeated attention calculations.
Under suitable conditions, a growing subset of components suffices for fixed component-specific estimators to attain the same limiting distributions as if the attention parameter were known.
Simulation studies support the theoretical findings and demonstrate the computational advantage of the two-stage procedure.
An application to 21,800 accounting-strategy risk series shows that feature-guided attention improves forecasting accuracy across five base models.

\end{abstract}
\noindent\textit{Keywords:} Cross-component dependence; forecasting; quasi-maximum likelihood; subsampling; two-stage estimation.

\section{Introduction}

High-dimensional time-series are common in economics, finance, retail demand, transportation, and many other empirical applications.
For such data, each component has its own dynamics and may also depend on lagged information from related components. 
The standard vector autoregression (VAR) model is a natural tool for modelling this type of dependence \citep{lutkepohl2005new,kilian2017structural}.
However, a standard unrestricted VAR model uses a full cross-component coefficient matrix, and hence the number of autoregressive coefficients grows quadratically with the number of series. 
This makes direct estimation difficult when the panel is large and the sample size is limited.

To address this issue, various useful solutions have been proposed. They can be roughly grouped into three categories.
The first category uses sparsity in the high-dimensional coefficient matrix. If only a small number of cross-effects are important, sparse regularisation is a natural choice \citep{basu2015regularized,han2015direct,kock2015oracle}.
A more structured sparse form assumes banded autoregressive coefficient matrices when the components have a natural ordering \citep{guo2016high,gao2019banded}. 
The second category uses dimension reduction either for the observed series or for the transition matrices. 
A typical approach is to summarise many time-series by a small number of common factors \citep{fan2011high,fan2016projected,lin2020regularized}.
Other methods impose low-dimensional structures directly on the transition matrices, such as low-rank, factor-type, or tensor structures \citep{basu2019low,wang2022common,wang2022high}.
The third category uses a prespecified network or weight matrix to describe cross-component dependence \citep{dou2016generalized,zhu2017network,zhu2020multivariate,armillotta2023nonlinear}. 
Recent extensions further accommodate community or grouped heterogeneity in network autoregressive models \citep{chen2023community,liu2024two}.
These methods have greatly enriched high-dimensional VAR modelling capability and are effective when sparsity, a low-dimensional structure, or an observed network is available.
However, these structures may be difficult to verify in practice, and a naturally observed network may not be available.
In such cases, we may observe component-level features from domain knowledge, metadata, textual descriptions, and other sources.

These features offer a natural way to describe how different components are related.
We therefore use component-level feature vectors to construct a row-normalised weight matrix for modelling cross-component dependence.
Motivated by the attention mechanism in \cite{vaswani2017attention}, we let the weight from one component to another depend on their feature similarity.
The resulting model is called vector autoregression with attention (VARA).
It keeps the component-specific autoregressive term in a VAR model and uses a component-specific coefficient to capture the effect of the attention-weighted lag.
This allows different components to have different dynamics under a shared rule for constructing cross-component weights.
Therefore, VARA can use lagged information from other components without requiring a network given in advance, while its parameter dimension grows linearly with the number of components.

The main contribution of this paper is to provide a feature-guided VAR framework together with its estimation theory.
We establish the strict stationarity of VARA and derive joint asymptotic normality for fixed-dimensional linear combinations of the quasi-maximum likelihood estimator (QMLE) under non-Gaussian innovations, allowing the parameter dimension to grow.
The theory reveals that the shared attention parameter benefits from information pooled across component equations and is estimated at a faster rate than the component-specific parameters.  
For larger panels where the number of series is much larger than the sample size, we develop a two-stage estimation procedure. We first characterise the accuracy required of a pilot estimator to obtain consistency and oracle asymptotic normality for a fixed component. 
We then construct such a pilot estimator by subsampling component contributions to the concentrated log-quasi-likelihood, reducing the repeated computation involved in estimating the attention parameter.
The resulting component-specific estimators retain the same limiting distributions as if the attention parameter were known, even when the pilot uses a vanishing fraction of the components.

\section{Methodology}

\subsection[A VAR Model with Attention]{A VAR Model with Attention}
\label{subsec:vara_model}
\label{subsec:high_dim_time_series}
\label{sec: cross-component-dependency}

Consider a high-dimensional time-series $\{\by_t\}$ with $1\le t\le T$.
Here, $\by_t=(Y_{tk}: 1\le k\le p)\in\R^p$ is a $p$-dimensional vector and $Y_{tk}$ is the observation collected from the $k$-th component at time point $t$.
We assume throughout the rest of this article that the $Y_{tk}$s have been appropriately centred so that $\E(Y_{tk})=0$.
A straightforward way to model $\{\by_t\}$ is to fit a separate autoregression to each component series $\{Y_{tk}:0\le t\le T\}$.
In practice, this approach often provides reasonable forecasts.
However, these forecasts may be further improved by incorporating useful lagged information from other components.
For example, useful information for forecasting $Y_{t+1,k}$ may be carried by both $Y_{tk}$ and $Y_{tk'}$ with $k'\ne k$.
A standard VAR model can accommodate this cross-component dependence by allowing each component to depend on all lagged components.
However, the resulting coefficient matrix contains $O(p^2)$ unknown coefficients.
Consequently, direct estimation becomes difficult when the time-series dimension $p$ is large relative to the available sample size $T$.

This motivates us to develop a parsimonious model for high-dimensional time-series.
The model retains a separate autoregressive term for each component and uses a weighted lag to capture cross-component dependence.
Specifically, we propose the following model:
\begin{align}\label{eq:VARA}
     \by_t =  \diag(\balpha) \by_{t-1} + \diag(\bbeta)\bW  \by_{t-1} +  \bve_t,
\end{align}
where $\balpha=(\alpha_k: 1\le k\le p)\in\R^p$ contains the component-specific autoregression coefficients, $\bbeta=(\beta_k: 1\le k\le p)\in\R^p$ collects the component-specific coefficients on the cross-component lag term, and $\{\bve_t\}$ is an i.i.d. sequence of $p$-dimensional innovation vectors, with $\bve_t=(\ve_{tk})\in\R^p$. The coordinates of each $\bve_t$ are mutually independent, with $\E(\ve_{tk})=0$ and $\var(\ve_{tk})=\sigma_k^2$.

Most importantly, $\bW = (w_{k_1k_2}: 1\le k_1,k_2\le p) \in \R^{p \times p}$ is a weight matrix reflecting the cross-component dependence of the time-series $\{\by_t\}$.
Note that the time-series dependence between $Y_{tk}$ and $Y_{t-1,k}$ is already reflected by $\alpha_k Y_{t-1,k}$ in \eqref{eq:VARA}. Therefore, for the weight matrix $\bW$, we require that $w_{kk}=0$ for any $1\le k\le p$. Moreover, we require that $w_{k_1k_2}\ge 0$ for any $1\le k_1\ne k_2 \le p$.
We further require the matrix $\bW$ is row-normalised such that $\sum_{k_2=1}^p w_{k_1k_2} = 1$ for every $1\le k_1 \le p$. 
Intuitively, row normalisation makes the cross-component lag a weighted average of the other series. The weights determine their relative contributions, while $\beta_k$ determines the overall effect of this weighted average on component $k$.
As one can see, the model \eqref{eq:VARA} is flexible. It allows for not only component-wise time-series modelling through $\diag(\balpha) \by_{t-1}$, but the cross-component dependence through $\diag(\bbeta)\bW \by_{t-1}$.

To complete the model specification for \eqref{eq:VARA}, there remains an important question to be addressed. That is the specification of the weights $w_{k_1k_2}$. To this end, we further assume for each time-series component $k$ a feature vector $\bZ_k = (Z_{kj})\in \R^q$. These feature vectors are time-invariant and treated as fixed throughout the theoretical analysis; therefore, for any given $\gamma$, $\bW(\gamma)$ is non-random.
In applications, the feature vector $\bZ_k$ may encode time-invariant component attributes, such as categorical metadata or embeddings of textual descriptions.
For our Accounting-Signal Risk application, each component is the log-risk series of a portfolio formed from an accounting signal, and we construct $\bZ_k$ from metadata describing that signal's accounting formula. 

Since $\bZ_k$ is a feature vector representing the $k$-th time-series component, the cross-component similarity measure can be naturally defined as $s_{k_1 k_2}=\bZ_{k_1}^\top \bZ_{k_2}$.
Motivated by the row-normalised exponential weighting form in the attention mechanism \citep{vaswani2017attention}, we specify these weights as follows:
\begin{align}
    w_{k_1 k_2}(\gamma) = \exp\Big( \gamma a_p s_{k_1 k_2}\Big) \bigg\{ \sum_{k'\ne k_1} \exp\Big( \gamma a_p s_{k_1 k'} \Big) \bigg\}^{-1}, \label{eq:W(gamma)}
\end{align}
for $1\le k_1\ne k_2\ \le p$, and set $w_{kk}(\gamma)=0$ for any $1\le k\le p$.
Here, $\gamma\in\R$ is the scalar parameter to be estimated, and $a_p>0$ is a deterministic scaling factor that may depend on $p$.
This specification automatically gives larger weights to components with larger similarities when $\gamma>0$. 
To motivate the scaling $a_p$, consider $\gamma>0$ and a row with $m=O(1)$ useful components having similarity level $s_+$, while the remaining $p-m$ components having a lower similarity level $s_-<s_+$. Under the above weighting scheme, the total weight assigned to the useful components is approximately
\begin{align*}
	\frac{m\exp(\gamma a_p s_+)}{m\exp(\gamma a_p s_+)+(p-m)\exp(\gamma a_p s_-)}
	= \frac{m}{m+(p-m)\exp(-\gamma a_p\Delta_s)},
\end{align*}
where $\Delta_s=s_+-s_-$.
This calculation motivates a logarithmic scaling in $p$ to balance the growing number of lower-similarity components. We therefore take $a_p=\log(p)$, with $\gamma$ controlling the emphasis placed on feature similarity.
Following the terminology of \cite{vaswani2017attention}, we refer to $\bW\in\R^{p\times p}$ as an attention matrix.
This completes the specification of our vector autoregression model with attention (VARA). The model accommodates both component-specific dynamics and cross-component dependence, while its number of unknown parameters grows linearly with the number of components.

\subsection{A Quasi-Maximum Likelihood Estimator}
\label{subsec:qmle}

Since $\{\by_t\}$ is a time-series, we first investigate its stationary distribution.
For convenience, we define $\bG = \diag(\balpha) + \diag(\bbeta)\bW$. Then we can rewrite the VARA model \eqref{eq:VARA} as $\by_t = \bG \by_{t-1} + \bve_t$.
For an arbitrary vector $\bv=(v_k)\in\R^p$, we denote $\|\bv\|_\infty = \max_{1\le k\le p}|v_k|$.

\begin{proposition}\label{prop:stationary}
		Assume that there exists an absolute constant $\rho\in(0,1)$ such that $\|\balpha\|_{\infty}+\|\bbeta\|_{\infty}\le\rho$. Then, for each $p$, the VARA model \eqref{eq:VARA} admits a unique strictly stationary solution with a finite first moment. Specifically, the solution is $\by_t=\sum_{j=0}^{\infty}\bG^j\bve_{t-j}$ and satisfies $\max_{1\le k\le p}\E|Y_{tk}|\le(1-\rho)^{-1}\max_{1\le k\le p}\E|\ve_{tk}|$.
\end{proposition}

Throughout the theoretical analysis, $\{\by_t\}$ denotes the stationary solution in Proposition \ref{prop:stationary}.
Let $\btheta = (\gamma, \balpha^\top, \bbeta^\top, \bsigma^{2\top})^\top \in\R^{3p+1}$ collect all parameters, where $\bsigma^2 = (\sigma_k^2)\in\R^p$. We next consider estimating these unknown parameters by quasi-maximum likelihood estimation (QMLE).
Specifically, we temporarily assume that the innovation vector $\bve_t$ follows a normal distribution $\mN(\zero, \bSigma_\ve)$ with $\bSigma_\ve=\diag(\bsigma^2)\in\R^{p\times p}$.
Then by \eqref{eq:VARA}, the log-quasi-likelihood function with respect to $\btheta$ can be written as
\begin{align} \label{eq:qmle}
	\ell(\btheta) = -\frac{pT}{2}\log(2\pi) - \frac{T}{2}\log(|\bSigma_\ve|)  - \frac{1}{2} \sum_{t=1}^T \mE_t^\top \bSigma_\ve^{-1} \mE_t,
\end{align}
where $\mE_t = \by_t - \bG\by_{t-1} $ and $\bG = \diag(\balpha) + \diag(\bbeta)\bW$.
Let $\dot \ell(\btheta)\in\R^{(3p+1)}$ and $\ddot \ell(\btheta)\in\R^{(3p+1)\times (3p+1)}$ denote the gradient and Hessian of $\ell(\btheta)$, respectively.
Denote $\bV = T^{-1}\cov\{\dot \ell(\btheta) \} $ and $\bH = -T^{-1}\E\{\ddot \ell(\btheta)\}   $ at the true value of $\btheta$.
Let $\wh\btheta=(\wh\gamma,\wh\balpha^\top,\wh\bbeta^\top,\wh\bsigma^{2\top})^\top$ denote the consistent local maximiser of $\ell(\btheta)$ in the interior of $\Theta$.
We refer to $\wh\btheta$ as the QMLE. 
We remark that the normality assumption is introduced solely for the derivation of the log-likelihood function \eqref{eq:qmle}.
In fact, as to be demonstrated in Theorem \ref{thm:qmle}, the consistency and asymptotic normality of $\wh\btheta$ do not rely on this stringent assumption.
Specifically, to establish the asymptotic properties of $\wh \btheta$, the following technical conditions are needed.

\begin{enumerate}[(C1)]
	\item ({\sc Parameter Space}) Assume that the true value of $\btheta$ belongs to the interior of a compact set $\Theta \subset \R^{3p+1}$ and is uniformly separated from the boundary of $\Theta$. \label{cond:para_space}

	\item ({\sc Innovations}) Assume that $\{\bve_t\}$ is an i.i.d. sequence of $p$-dimensional random vectors. The coordinates of each $\bve_t=(\ve_{tk})\in\R^p$ are independent and satisfy $\E(\ve_{tk})=0$, $\E(\ve_{tk}^2)=\sigma_k^2$, $\E(\ve_{tk}^3)=0$, $\E(\ve_{tk}^4/\sigma_k^4)=\kappa_4$, and $c_{\min}\le\sigma_k^2\le c_{\max}$ for each $1\le k\le p$, where $\kappa_4$, $c_{\min}$, and $c_{\max}$ are constants.
    Further assume that $\bve_{t}$ is a sub-Gaussian random vector satisfying $\|\bve_{t}\|_{\psi_2}  = \sup_{\bu\in\R^p:\|\bu\|_2=1}\|\bu^\top \bve_t \|_{\psi_2}\le K_{\bve}$ for some constant $K_{\bve}>0$. Here, for a random variable $X\in\R$, its Orlicz $\psi_2$-norm is defined as $\|X\|_{\psi_2} = \inf\{\lambda>0:\E \exp(X^2 / \lambda^2) \le 2\} $.
    \label{cond:noise}

    \item ({\sc Attention Mechanism}) Assume that $\max_{1\le k_1,k_2\le p}|s_{k_1k_2}|\le B_s$.
    There is a compact interval neighbourhood $\mN_\gamma$ of the true value $\gamma$, with its radius bounded below independently of $p$ and $T$, such that
    \begin{align*}
    \sup_{\gamma^*\in\mN_\gamma}
    \max_{r\in\{0,1,2,3\}}\max_{\nu\in\{1,\infty\}}
    \left\|\frac{\partial^r\bW(\gamma^*)}{\partial\gamma^r}\right\|_\nu\le C_W.
    \end{align*}
    Here $r=0$ corresponds to $\bW(\gamma^*)$ itself.
    The norms $\|\cdot\|_1$ and $\|\cdot\|_\infty$ denote the maximum absolute column and row sums, respectively, and $B_s,C_W$ are constants independent of $p$ and $T$. \label{cond:attention}

    \item ({\sc Positive Definiteness}) Let $\bK_p=\diag\{p^{-1/2},1,\dots,1\}\in\R^{(3p+1)\times(3p+1)}$ be a scaling matrix,
	and define $\wt \bV=\bK_p \bV \bK_p$ and $\wt\bH = \bK_p \bH \bK_p$ as the scaled versions of $\bV$ and $\bH$, respectively. Assume that all the eigenvalues of $\wt \bV$ and $\wt \bH$ lie in $[\lambda_{\min}, \lambda_{\max}]$ for two positive constants $0<\lambda_{\min} \le \lambda_{\max} < \infty$ independent of $p$ and $T$. \label{cond:pd}
\end{enumerate}
First, Condition \ref{cond:para_space} assumes that the parameter space is compact, which is a standard regularity condition in the $M$-estimation literature \citep{van2000asymptotic}.
Second, Condition \ref{cond:noise} imposes moment and tail assumptions on the innovation vector $\bve_t$.
The sub-Gaussian assumption enables us to apply certain deviation bounds when $p$ diverges with $T$.
This assumption is standard in the high-dimensional statistics literature \citep{wainwright2019high,vershynin2026highdimensional} and weaker than the Gaussian assumption employed in \cite{basu2015regularized}.
Third, Condition \ref{cond:attention} bounds the similarities and limits the total attention assigned to any one component as the panel grows.
It also controls how sharply the attention allocation can change as $\gamma$ varies near its true value.
Finally, Condition \ref{cond:pd} assumes the scaled sensitivity matrix $\wt\bH$ and the scaled variability matrix $\wt\bV$ are well-conditioned at the true value of $\btheta$.
Because $\gamma$ enters every component equation, its score and curvature aggregate contributions across the panel, whereas those for a component-specific parameter involve one equation.
The factor $p^{-1/2}$ in $\bK_p$ accounts for the resulting difference in scale between the $\gamma$ block and the other blocks of $\bH$ and $\bV$.

We then give the asymptotic properties of $\wh \btheta$ in the following theorem.
\begin{theorem}\label{thm:qmle}
	Suppose the conditions in Proposition \ref{prop:stationary} hold and further assume Conditions \ref{cond:para_space}--\ref{cond:pd} and $p\log(p)/T\to0$.
	Then for any deterministic matrix sequence $\bA\in\R^{L\times(3p+1)}$ with fixed $L$ and $\sup_p\|\bA\|_2<\infty$, we have $\sqrt{T}\bA\bK_p^{-1}(\wh\btheta-\btheta)\tod\mN(\zero,\bJ)$ as $T\to\infty$, provided that $\bA\wt\bH^{-1}\wt\bV\wt\bH^{-1}\bA^\top\to\bJ$ for some positive definite matrix $\bJ\in\R^{L\times L}$.
\end{theorem}

\noindent
A key technical step is to control the scaled difference between the empirical and population Hessians under temporal dependence and increasing dimension.
To this end, we apply the Hanson--Wright inequality \citep[Theorem 6.2.2]{vershynin2026highdimensional} to quadratic forms and martingale exponential bounds \citep{fan2015exponential} to terms that are linear in the innovations.
The growth condition $p\log(p)/T\to0$ ensures convergence of the scaled empirical Hessian and makes the remainder in the asymptotic linearisation negligible.

Since we allow the dimension of the parameter vector $\btheta$ to diverge with the sample size $T$, we consider the linear combinations of $\wh\btheta$ through an arbitrary matrix $\bA\in\R^{L\times (3p+1)}$ with a fixed projection dimension $L$ \citep{fan2004nonconcave,gao2025penalized}.
For example, taking $\bA=\be_1^\top$ gives $\sqrt{Tp}(\wh\gamma-\gamma)\tod\mN(0,J_1)$, where $J_1=\lim_{T\to\infty}\be_1^\top\wt\bH^{-1}\wt\bV\wt\bH^{-1}\be_1$, provided this limit exists as required by Theorem \ref{thm:qmle}.
Taking $\bA = \be_k^\top$ with $k\ne 1$ also gives $\sqrt{T} (\wh\theta_k - \theta_k) \tod \mN(0, J_{k})$ as $T\to\infty$, where $J_{k} = \lim_{T\to\infty}\be_k^\top\wt\bH^{-1}\wt\bV\wt\bH^{-1}\be_k$.
Thus, the shared parameter $\gamma$ is estimated at rate $\sqrt{Tp}$, while each component-specific parameter is estimated at rate $\sqrt T$.
This difference in rates is intuitive because information about $\gamma$ accumulates across all $p$ component equations, whereas each component-specific parameter enters only its corresponding equation. 
In addition, if we impose normality assumption on the innovations, $\bH=\bV$, so the sandwich covariance simplifies to $\wt\bH^{-1}\wt\bV\wt\bH^{-1}=\wt\bH^{-1}$.

\subsection{\texorpdfstring{A Scalable Two-Stage Estimation Procedure for $p\gg T$}{A Scalable Two-Stage Estimation Procedure for p >> T}}
\label{subsec:two_stage_estimation}

Theorem \ref{thm:qmle} provides a joint asymptotic characterisation of fixed-dimensional projections of the full $(3p+1)$-dimensional QMLE $\wh\btheta$.
This result requires the growth condition $p\log(p)/T\to0$.
However, in some applications, the time-series dimension $p$ could be much larger than the sample size $T$. One typical example is the product sales forecasting problem on a leading e-commerce platform, where the number of products $p$ could be in the order of tens of thousands, while the sample size $T$ could be only in the order of hundreds. 
In such settings, the growth condition in Theorem \ref{thm:qmle} is no longer satisfied.
Nevertheless, for each fixed $k$, the parameter block $(\alpha_k,\beta_k,\sigma_k^2)$ remains finite-dimensional.
This raises the question of whether reliable estimation and inference for a fixed component are still possible when $p\gg T$. 
Motivated by the row-wise estimation method of \citet{dou2016generalized}, we develop the two-stage estimation procedure below.

Suppose for now that a pilot estimator $\widehat\gamma^{(0)}$ of $\gamma$ is available.
The attention matrix $\bW(\wh\gamma^{(0)})$ can then be constructed accordingly.
Replacing $\gamma$ by the pilot estimator gives the following component-wise log-quasi-likelihood, which we maximise separately for each $k$ to estimate $(\alpha_k,\beta_k,\sigma_k^2)$:
\begin{align*}
	\ell_k(\phi_k, \sigma_k^2;\wh\gamma^{(0)}) =& -\frac{T}{2}\log(\sigma_k^2) - \frac{1}{2\sigma_k^2} \sum_{t=1}^T \bigg\{Y_{tk} - \alpha_k Y_{t-1,k} - \beta_k \sum_{k'\ne k} w_{kk'}(\wh\gamma^{(0)}) Y_{t-1,k'}\bigg\}^2\\
	=&-\frac{T}{2}\log(\sigma_k^2) - \frac{1}{2\sigma_k^2} \{\bY_k - \bX_k(\wh\gamma^{(0)}) \phi_k\}^\top \{\bY_k - \bX_k(\wh\gamma^{(0)}) \phi_k\},
\end{align*}
where $\phi_k = (\alpha_k, \beta_k)^\top\in\R^2$ and $\bY_k = (Y_{1k}, \dots, Y_{Tk})^\top \in\R^T$.
The design matrix is $\bX_k(\gamma)=\big(X_{0k}(\gamma)^\top,\dots,X_{T-1,k}(\gamma)^\top\big)^\top \in\R^{T\times 2}$, where the regressor vector is $X_{tk}(\gamma) = \big(Y_{tk}, \sum_{k'\ne k} w_{kk'}(\gamma)Y_{tk'} \big)^\top\in\R^2$.
Maximising this log-quasi-likelihood gives the explicit estimators for $\phi_k$ and $\sigma_k^2$ as
\begin{align}
\begin{gathered}\label{eq:explicit}
	\wt\phi_k(\wh\gamma^{(0)}) = \big\{\bX_k(\wh\gamma^{(0)})^\top \bX_k(\wh\gamma^{(0)})\big\}^{-1} \bX_k(\wh\gamma^{(0)})^\top \bY_k, \\
	\wt\sigma_k^2(\wh\gamma^{(0)}) = T^{-1} \Big\{\bY_k - \bX_k(\wh\gamma^{(0)}) \wt\phi_k(\wh\gamma^{(0)})\Big\}^\top \Big\{\bY_k - \bX_k(\wh\gamma^{(0)}) \wt\phi_k(\wh\gamma^{(0)})\Big\}. 
\end{gathered}
\end{align}
Intuitively, if the pilot estimator satisfies $\wh\gamma^{(0)}-\gamma=o_p(1)$, Condition \ref{cond:attention} ensures that $\bW(\wh\gamma^{(0)})$ is close to $\bW(\gamma)$.
The estimators $\wt\phi_k(\wh\gamma^{(0)})$ and $\wt\sigma_k^2(\wh\gamma^{(0)})$ are then expected to be consistent for each fixed component.
The following theorem makes this intuition precise and gives the pilot accuracy needed for asymptotic normality.
Before stating the formal results, we first give some additional notation.
Define $\bE_{\phi_k}\in\R^{(3p+1)\times 2}$ as a selection matrix such that $\bE_{\phi_k}^\top \btheta = \phi_k$.
Define $\bH_{\phi_k} = \bE_{\phi_k}^\top \bH \bE_{\phi_k} \in\R^{2\times 2}$ as the corresponding sensitivity matrix for $\phi_k$.

\begin{theorem}\label{thm:two_stage_est}
Assume the conditions in Proposition \ref{prop:stationary} and Conditions \ref{cond:para_space}--\ref{cond:attention} hold.
For a fixed $k$, suppose that all eigenvalues of $\bH_{\phi_k}$ lie in $[\lambda_{\min}',\lambda_{\max}']$, where $0<\lambda_{\min}'\le\lambda_{\max}'<\infty$ are independent of $p$ and $T$.
Then the following statements hold as $T\to\infty$:
	\begin{enumerate}[(i)]
\item if $\wh\gamma^{(0)}-\gamma=o_p(1)$, then $\|\wt\phi_k(\wh\gamma^{(0)})-\phi_k\|_2\toprob0$ and $\wt\sigma_k^2(\wh\gamma^{(0)})-\sigma_k^2\toprob0$;
\item if $\wh\gamma^{(0)}-\gamma=o_p(T^{-1/2})$, then
\begin{gather*}
\sqrt T\,\bH_{\phi_k}^{1/2}\{\wt\phi_k(\wh\gamma^{(0)})-\phi_k\}\tod\mN(\zero,\bI_2),\\
\frac{\sqrt T\{\wt\sigma_k^2(\wh\gamma^{(0)})-\sigma_k^2\}}{\sigma_k^2}\tod\mN(0,\kappa_4-1),
\end{gather*}
where $\bH_{\phi_k}^{1/2}$ is the symmetric positive-definite square root of $\bH_{\phi_k}$.
\end{enumerate}
\end{theorem}
\noindent
Under Condition \ref{cond:pd}, the eigenvalue condition on $\bH_{\phi_k}$ is automatically satisfied for each $1\le k\le p$.
Theorem \ref{thm:two_stage_est} clarifies how the accuracy of the pilot estimator affects the estimation of the component-specific parameters.
Part (i) shows that a consistent pilot estimator is sufficient for consistency of the estimators for each fixed component.
Part (ii) shows that, with a pilot error of $o_p(T^{-1/2})$, the estimators have the same limiting distributions as if $\gamma$ were known.
Their oracle asymptotic covariances are $\bH_{\phi_k}^{-1}$ and $(\kappa_4-1)\sigma_k^4$, respectively.
It therefore remains to construct a pilot estimator that attains the rate required in Theorem \ref{thm:two_stage_est}(ii).

A natural pilot estimator can be obtained by profiling the component-specific parameters out of the full quasi-likelihood. Specifically, substituting $\wt\phi_k(\gamma)$ and $\wt\sigma_k^2(\gamma)$ into \eqref{eq:qmle} gives the concentrated log-quasi-likelihood function (ignoring constants) with respect to $\gamma$ as
\begin{align*}
	\ell^c(\gamma) =& - \frac{T}{2} \sum_{k=1}^p \log\big\{\wt\sigma_k^2(\gamma)\big\}, \end{align*}
where $\wt \sigma_k^2(\gamma)=T^{-1} \big\{\bY_k - \bX_k(\gamma) \wt\phi_k(\gamma)\big\}^\top \big\{\bY_k - \bX_k(\gamma) \wt\phi_k(\gamma)\big\}$.
By optimising $\ell^c(\gamma)$ with respect to $\gamma$ and substituting the solution into $\wt\phi_k(\gamma)$ and $\wt\sigma_k^2(\gamma)$ for each $k$, we can obtain the profile representation of the QMLE. 
Although the optimisation of $\ell^c(\gamma)$ is one-dimensional, evaluating the objective function still requires all $p$ component-specific likelihood contributions.
For each candidate value of $\gamma$, one needs to calculate the attention-weighted lag and the residual sum of squares for every component. 
When $p$ is very large, repeating this calculation over many candidate values of $\gamma$ can be computationally demanding.
This motivates us to estimate $\gamma$ using only a subset of the component-specific likelihood contributions.

Specifically, let $\mI_{m_p}\subset\{1,\ldots,p\}$, with $|\mathcal I_{m_p}|=m_p$, be drawn uniformly without replacement and independently of the observed time-series. The subset is drawn once and kept fixed throughout the optimisation over $\gamma$. 
We then define the subsampled concentrated log-quasi-likelihood function as
\begin{align*}
	\ell^c_{\mI_{m_p}}(\gamma) =& - \frac{T}{2} \sum_{k\in\mI_{m_p}} \log\big\{\wt\sigma_k^2(\gamma)\big\}.
\end{align*}
Let $\wh\gamma^c_{m_p}$ denote the consistent local maximiser of $\ell^c_{\mI_{m_p}}(\gamma)$.
For each candidate value of $\gamma$, computing $\wt\sigma_k^2(\gamma)$ for a single component requires $O(Tp)$ operations.
The computational cost of each likelihood evaluation is therefore reduced from $O(Tp^2)$ for the full concentrated likelihood to $O(Tm_pp)$ for its subsampled version.
The following theorem describes how $m_p$ affects the accuracy of this pilot estimator.
It also includes the full concentrated likelihood as the special case $m_p=p$.

\begin{theorem}
\label{thm:gamma_est}
	Assume the conditions in Proposition \ref{prop:stationary} hold and further assume Conditions \ref{cond:para_space}--\ref{cond:pd}.
	Suppose $p^{-1}\bH_{\gamma|-\gamma}\to\omega_\gamma$ for some positive constant $\omega_\gamma$, where $\bH_{\gamma|-\gamma}=\bH_{\gamma\gamma}-\bH_{\gamma,-\gamma}\bH_{-\gamma,-\gamma}^{-1}\bH_{-\gamma,\gamma}$.
	Let $1\le m_p\le p$ and $m_p\to\infty$ as $T\to\infty$.
	Then the following statements hold:
	\begin{enumerate}[(i)]
		\item if $\log(p)/T\to0$, then $\sqrt{T}(\wh\gamma^c_{m_p}-\gamma)=O_p\left(\frac{1}{\sqrt{m_p}}+\sqrt{\frac{\log(p)}{T}}\right)$;
		
		\item if $m_p\log(p)/T\to0$, then $\sqrt{Tm_p}(\wh\gamma^c_{m_p}-\gamma)\tod\mN(0,\omega_\gamma^{-1})$ as $T\to\infty$.
	\end{enumerate}
\end{theorem}
\noindent
By Theorem \ref{thm:gamma_est}(i), $\sqrt T(\wh\gamma^c_{m_p}-\gamma)=o_p(1)$ whenever $\log(p)/T\to0$ and $m_p\to\infty$ as $T\to\infty$.
With this pilot, the estimators for each fixed component have the oracle limiting distributions in Theorem \ref{thm:two_stage_est}(ii), even when $p\gg T$.
The subset size $m_p$ can grow much more slowly than $p$, reducing the repeated cost of estimating $\gamma$ while preserving these limits.
For inference on $\gamma$ itself, Theorem \ref{thm:gamma_est}(ii) establishes asymptotic normality under a stronger condition $m_p\log(p)/T\to0$. 
When $m_p=p$, the subsampled concentrated likelihood reduces to the full concentrated log-quasi-likelihood, and part (ii) gives the $\sqrt{Tp}$ convergence rate for its local maximiser under $p\log(p)/T\to0$.
In this case, part (ii) recovers the limiting distribution of $\sqrt{Tp}(\wh\gamma-\gamma)$ in Theorem \ref{thm:qmle} with $\bA=\be_1^\top$, including the limiting variance $\omega_\gamma^{-1}$.

\section{Numerical Experiments}
\label{sec: numerical-experiments}

To examine the finite sample performance of the proposed methods, we conduct a number of simulation experiments under low-dimensional and high-dimensional settings in this section.
The common part of the data-generating process is specified as follows. We generate the feature vectors $\bZ_k$ with a clustered structure. Specifically, we first independently generate $G$ cluster centres $\bmu_g\sim \mN(\zero,\bI_q)$ for $1\le g\le G$, where $q=50$. For each $1\le k\le p$, we independently draw a cluster label $c_k$ from the uniform distribution on $\{1,\dots,G\}$ and generate $\bxi_k\sim \mN(\zero,0.1\bI_q)$. We then set $\wt\bZ_k=\bmu_{c_k}+\bxi_k$ and normalise it as $\bZ_k=\wt\bZ_k/\|\wt\bZ_k\|_2$. 
We construct $\bW(\gamma)$ according to \eqref{eq:W(gamma)}, with $a_p=\log(p)$ and $\gamma = 1$.
The elements of $\balpha$ are randomly generated from the uniform distribution $\textup{Unif}(-0.2, 0.2)$, while the elements of $\bbeta$ are randomly generated from $\textup{Unif}(0.55, 0.75)$. 
The stated supports imply $\|\balpha\|_{\infty}+\|\bbeta\|_{\infty}\le0.95$, so the uniform stationarity condition in Proposition \ref{prop:stationary} holds with $\rho=0.95$.
Similarly, the elements of $\bsigma^2$ are randomly generated from $\textup{Unif}(0.5, 1)$. 
We generate $\ve_{tk}=\sigma_k v_{tk}$, where the $v_{tk}$ are independent across $t$ and $k$, with $\E(v_{tk})=0$ and $\E(v_{tk}^2)=1$.
In each simulation setting, $v_{tk}$ follows either the standard normal distribution, $\textup{Unif}(-\sqrt{3},\sqrt{3})$, or the Laplace distribution with density $f(x)=2^{-1/2}\exp(-\sqrt{2}|x|)$.
The normal and uniform cases satisfy Condition \ref{cond:noise}, while the Laplace case assesses robustness to exponential tails.
Given the independent innovation sequence $\{\bve_t: 0 \le t \le T\}$, we set $\by_0=\bve_0$ and generate $\by_1,\ldots,\by_T$ from the VARA model \eqref{eq:VARA}, without a burn-in period.
The specific simulation designs are summarised in Table~\ref{tab:simulation_design}.

\begin{table}[htbp]
  \centering
  \caption{Simulation designs.}
  \label{tab:simulation_design}
  \begin{tabular}{lrrrl}
    \toprule
    Dimension & $T$ & $p$ & $G$ & Method \\
    \midrule
    Low & 100, 200, 500 & $8, 12, 16$ & $2, 3, 4$ & QMLE \\
    High & 200, 400, 800 & $200, 500, 1600$ & $10, 20, 40$ & Two-stage \\
    \bottomrule
  \end{tabular}
\end{table}

For the QMLE, we jointly maximise the log-quasi-likelihood over all parameters using L-BFGS-B with analytical gradients.
We initialise $\gamma$ at $0.25$, $1.5$, and $3$, and retain the solution with the largest log-quasi-likelihood.
The innovation variances are parameterised on the log scale.
For the two-stage method, we first evaluate the full or subsampled concentrated log-quasi-likelihood on a coarse grid, refine the intervals around candidate maxima, and perform a bounded one-dimensional search within each interval.
We retain the value of $\gamma$ with the largest concentrated log-quasi-likelihood and then compute the component-specific estimators for all $p$ components using \eqref{eq:explicit}.

\subsection{Low-Dimensional Setting}

We consider low-dimensional cases with $T \in \{100, 200, 500\}$, $p \in \{8, 12, 16\}$, and $G\in\{2,3,4\}$.
For each simulation setting, we independently replicate the experiment $R=500$ times and compute the QMLE for each generated dataset.
Let $\wh\btheta^{(r)} = \big(\wh\gamma^{(r)}, \wh\balpha^{(r)\top}, \wh\bbeta^{(r)\top}, \wh\bsigma^{2(r)\top}\big)^\top$ denote the QMLE obtained in the $r$-th replication, $1\le r\le R$.
For $\bbeta$, we compute $\RMSE_{\bbeta} = \sqrt{(Rp)^{-1}\sum_{r=1}^R \|\wh\bbeta^{(r)}-\bbeta\|_2^2}$; the RMSEs for $\balpha$ and $\bsigma^2$ are computed similarly, while $\RMSE_{\gamma}=\sqrt{R^{-1}\sum_{r=1}^R(\wh\gamma^{(r)}-\gamma)^2}$.
To examine the validity of the asymptotic inference, we also construct a $95\%$ confidence interval for each parameter $\theta_j~(1\le j\le 3p+1)$.
Specifically, the corresponding empirical coverage probability (ECP) for $\theta_j$ is computed as
\begin{equation*}
  \text{ECP}_{\theta_j} = \frac{1}{R} \sum_{r=1}^{R}
  \mathbb{I}\bigg(
    \theta_j \in
    \left[
      \widehat{\theta}_j^{(r)} - z_{0.975}\widehat{\mathrm{se}}\left(\widehat{\theta}_j^{(r)}\right), ~
      \widehat{\theta}_j^{(r)} + z_{0.975}\widehat{\mathrm{se}}\left(\widehat{\theta}_j^{(r)}\right)
    \right]
  \bigg),
\end{equation*}
where $\mathbb{I}(\cdot)$ is the indicator function, $z_{0.975}$ denotes the $97.5\%$ quantile of the standard normal distribution, and $\widehat{\mathrm{se}}(\widehat{\theta}_j^{(r)})$ is computed using plug-in estimates of the matrices $\bH$ and $\bV$ in Theorem~\ref{thm:qmle}.
We summarise the coverage performance by $\text{ECP}_\gamma$, $\text{ECP}_{\balpha} = p^{-1}\sum_{k=1}^p \text{ECP}_{\alpha_k}$, $\text{ECP}_{\bbeta} = p^{-1}\sum_{k=1}^p \text{ECP}_{\beta_k}$, and $\text{ECP}_{\bsigma^2} = p^{-1}\sum_{k=1}^p \text{ECP}_{\sigma^2_k}$.
The QMLE results under normal, uniform, and Laplace innovations are shown in Table~\ref{tab:simulation_low_combined}.

\begin{table}[!htbp]
\centering
\small
\caption{Low-dimensional QMLE results from 500 replications per design. Each entry reports RMSE, with ECP in parentheses.}
\label{tab:simulation_low_combined}
\setlength{\tabcolsep}{4pt}
\begin{tabular}{lrrrrr}
\toprule
Innovation & $(T,p,G)$ & $\gamma$ & $\balpha$ & $\bbeta$ & $\bsigma^2$ \\
\midrule
Normal & $(100,8,2)$ & 1.115 (0.902) & 0.093 (0.946) & 0.191 (0.933) & 0.109 (0.918) \\
& $(200,12,3)$ & 0.363 (0.944) & 0.067 (0.950) & 0.146 (0.942) & 0.077 (0.937) \\
& $(500,16,4)$ & 0.099 (0.968) & 0.042 (0.953) & 0.095 (0.949) & 0.048 (0.943) \\
\addlinespace
Uniform & $(100,8,2)$ & 1.152 (0.912) & 0.096 (0.944) & 0.188 (0.935) & 0.071 (0.927) \\
& $(200,12,3)$ & 0.453 (0.952) & 0.066 (0.949) & 0.144 (0.946) & 0.049 (0.935) \\
& $(500,16,4)$ & 0.090 (0.942) & 0.043 (0.948) & 0.098 (0.940) & 0.031 (0.950) \\
\addlinespace
Laplace & $(100,8,2)$ & 1.078 (0.916) & 0.092 (0.952) & 0.188 (0.938) & 0.168 (0.900) \\
& $(200,12,3)$ & 0.303 (0.922) & 0.066 (0.952) & 0.146 (0.945) & 0.119 (0.925) \\
& $(500,16,4)$ & 0.103 (0.948) & 0.042 (0.952) & 0.097 (0.947) & 0.078 (0.936) \\
\bottomrule
\end{tabular}
\end{table}

From Table~\ref{tab:simulation_low_combined}, we have the following observations.
First, the results under normal, uniform, and Laplace innovations are qualitatively similar, suggesting robustness to the innovation distribution.
Second, the RMSEs for all parameters decrease as $T$ increases, supporting the consistency of the QMLE. 
In addition, the RMSEs for $\gamma$ decrease more rapidly than those for component-specific parameters, which is in line with the faster convergence rate of $\wh\gamma$ in Theorem~\ref{thm:qmle}. 
Third, when $T$ is sufficiently large, the ECPs of all parameters are close to the nominal $95\%$ level, supporting the asymptotic normality result in Theorem~\ref{thm:qmle}.

\subsection{High-Dimensional Setting}

We apply the two-stage estimation procedure described in Section~\ref{subsec:two_stage_estimation} to the high-dimensional designs $(T,p,G)=(200,200,10)$, $(400,500,20)$, and $(800,1600,40)$.
At the first stage, we estimate $\gamma$ by maximising the subsampled concentrated log-quasi-likelihood with $m_p=\lceil(\log_2 p)^2\rceil$.
The $m_p$ components are selected by simple random sampling without replacement.
For comparison, we also consider $m_p=p$, which corresponds to estimating $\gamma$ by maximising the full concentrated log-quasi-likelihood using all $p$ component likelihood contributions.
In both cases, the second stage estimates the component-specific parameters for all $p$ series.
For each design and innovation distribution, we use $R=500$ independent replications and compute the RMSEs as in the low-dimensional setting.
We report the ECPs for $\balpha$, $\bbeta$, and $\bsigma^2$ using plug-in standard errors.
In addition, we assess computational efficiency by reporting the average estimation CPU time per replication in seconds.
Timing includes both estimation stages and plug-in standard errors.
Table~\ref{tab:simulation_high_combined} gives the results under normal, uniform, and Laplace innovations.

\begin{table}[!htb]
\centering
\small
\setlength{\tabcolsep}{3pt}
\caption{High-dimensional two-stage results from 500 replications per design. Parameter columns report RMSE, with ECP in parentheses for $\balpha$, $\bbeta$, and $\bsigma^2$. Time is the mean estimation CPU time in seconds per replication.}
\label{tab:simulation_high_combined}
\begin{tabular}{@{}lrrrrrr@{}}
\toprule
$(T,p,G)$ & $m_p$ & $\gamma$ & $\balpha$ & $\bbeta$ & $\bsigma^2$ & Time (sec.) \\
\midrule
\multicolumn{7}{l}{Normal innovations} \\
$(200,200,10)$ & 200 & 0.328 & 0.070 (0.948) & 0.286 (0.944) & 0.077 (0.934) & 0.085 \\
& 59 & 0.614 & 0.070 (0.948) & 0.294 (0.940) & 0.077 (0.934) & 0.023 \\
$(400,500,20)$ & 500 & 0.106 & 0.049 (0.950) & 0.224 (0.946) & 0.054 (0.942) & 0.746 \\
& 81 & 0.330 & 0.049 (0.950) & 0.234 (0.940) & 0.054 (0.942) & 0.092 \\
$(800,1600,40)$ & 1600 & 0.052 & 0.035 (0.949) & 0.193 (0.949) & 0.038 (0.946) & 12.250 \\
& 114 & 0.222 & 0.035 (0.949) & 0.204 (0.941) & 0.038 (0.946) & 0.871 \\
\addlinespace
\multicolumn{7}{l}{Uniform innovations} \\
$(200,200,10)$ & 200 & 0.297 & 0.070 (0.947) & 0.285 (0.945) & 0.049 (0.939) & 0.084 \\
& 59 & 0.742 & 0.070 (0.947) & 0.294 (0.940) & 0.049 (0.939) & 0.023 \\
$(400,500,20)$ & 500 & 0.119 & 0.049 (0.949) & 0.223 (0.946) & 0.034 (0.944) & 0.715 \\
& 81 & 0.356 & 0.049 (0.949) & 0.234 (0.939) & 0.034 (0.944) & 0.092 \\
$(800,1600,40)$ & 1600 & 0.056 & 0.035 (0.949) & 0.193 (0.949) & 0.024 (0.947) & 12.151 \\
& 114 & 0.236 & 0.035 (0.949) & 0.203 (0.941) & 0.024 (0.947) & 0.824 \\
\addlinespace
\multicolumn{7}{l}{Laplace innovations} \\
$(200,200,10)$ & 200 & 0.309 & 0.069 (0.950) & 0.284 (0.945) & 0.120 (0.926) & 0.083 \\
& 59 & 0.588 & 0.069 (0.950) & 0.292 (0.942) & 0.120 (0.926) & 0.023 \\
$(400,500,20)$ & 500 & 0.110 & 0.049 (0.950) & 0.223 (0.946) & 0.085 (0.937) & 0.700 \\
& 81 & 0.335 & 0.049 (0.950) & 0.232 (0.940) & 0.085 (0.937) & 0.092 \\
$(800,1600,40)$ & 1600 & 0.057 & 0.035 (0.950) & 0.193 (0.949) & 0.060 (0.944) & 12.275 \\
& 114 & 0.230 & 0.035 (0.950) & 0.205 (0.940) & 0.060 (0.944) & 0.843 \\
\bottomrule
\end{tabular}
\end{table}

The results under normal, uniform, and Laplace innovations in Table~\ref{tab:simulation_high_combined} are qualitatively similar, suggesting robustness to the innovation distribution. Therefore, we focus on the normal case in the following discussion. 
First, for both choices of $m_p$, the RMSEs for all parameters decrease as $T$ increases, in line with the consistency results in Theorems~\ref{thm:two_stage_est}(i) and~\ref{thm:gamma_est}(i).
Second, the subsampled estimator of $\gamma$ has a larger RMSE than its counterpart with $m_p=p$, in line with the dependence of the estimation rate on $m_p$ in Theorem~\ref{thm:gamma_est}(i).
Nevertheless, the two choices of $m_p$ yield very similar RMSEs for $\balpha$, $\bbeta$, and $\bsigma^2$.
In addition, the reported ECPs for the component-specific parameters are comparable between the two choices of $m_p$ and are close to the nominal $95\%$ level at $T=800$.
These findings are consistent with Theorem~\ref{thm:two_stage_est}(ii), which shows that the second-stage estimators for fixed components have the oracle limiting distributions when the pilot is sufficiently accurate.
Third, subsampling substantially reduces computation time, with greater savings in the larger designs.
In particular, at $T=800$, the average CPU time decreases from $12.250$ seconds for $m_p=p$ to $0.871$ seconds for $m_p=\lceil(\log_2 p)^2\rceil$ per replication.
This gives a speedup of approximately $14$ times while maintaining comparable estimation accuracy and coverage for the component-specific parameters. 

To further examine the tradeoff between estimation accuracy and computational cost, we conduct an additional experiment with different subset sizes.
We fix $(T,p,G)=(800,1600,40)$ and consider $m_p\in\{50,100,200,400,800,1600\}$ under normal innovations, using $R=100$ replications.
In each replication, we use the same simulated panel and select the subsets using the first $m_p$ indices of a common uniform random ordering of the components.
We summarise estimation accuracy for the component-specific parameters using the pooled RMSE:
\begin{align*}
\RMSE_{\mathrm{pool}}(m_p)=\sqrt{\frac{\RMSE_{\balpha}^2(m_p)+\RMSE_{\bbeta}^2(m_p)+\RMSE_{\bsigma^2}^2(m_p)}{3}}.
\end{align*}
Mean CPU time includes both estimation stages and plug-in standard errors, as in Table~\ref{tab:simulation_high_combined}.

\begin{figure}[!htb]
\centering
\includegraphics[width=0.85\textwidth]{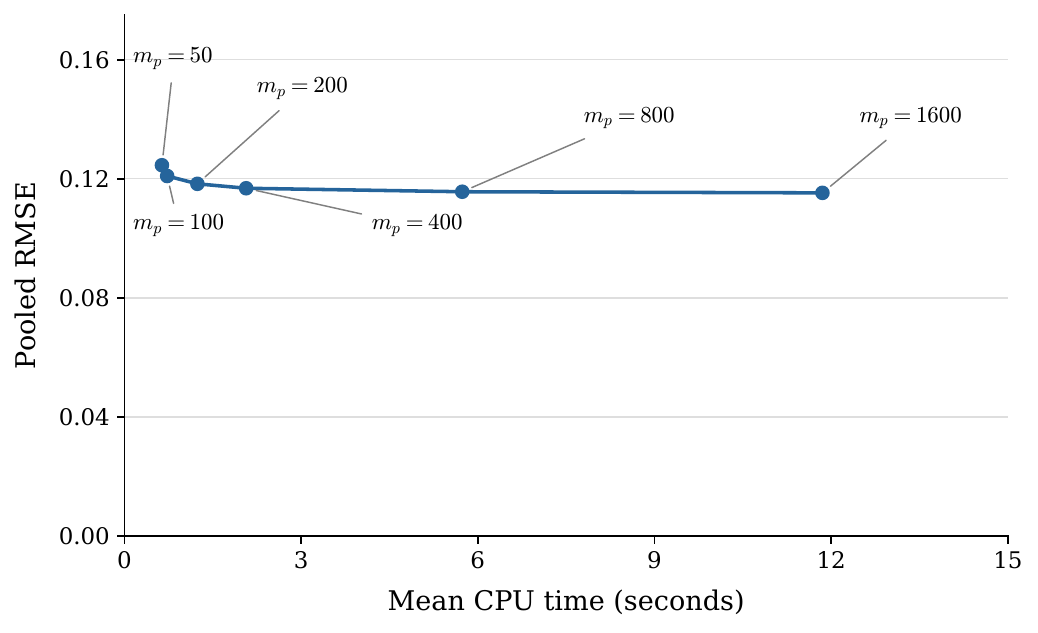}
\caption{Pooled RMSE versus mean CPU time for different subset sizes under normal innovations.}
\label{fig:pilot_sensitivity}
\end{figure}

Figure~\ref{fig:pilot_sensitivity} shows that the pooled RMSE decreases rapidly at smaller subset sizes and changes little once $m_p$ reaches $400$.
At that point, it is already close to the value obtained with all $m_p = p=1600$ components.
This pattern is consistent with Theorems~\ref{thm:gamma_est}(i) and~\ref{thm:two_stage_est}(ii): increasing $m_p$ improves the pilot estimate of $\gamma$, while a sufficiently accurate pilot gives the component-specific estimators their oracle limiting distributions.
Using all $1600$ components, however, requires substantially more CPU time, so a moderate subset size retains nearly the same estimation accuracy at a much lower computational cost.

\section{Forecasting the Accounting Signal Risk}
\label{sec: real_data_analysis}

\subsection{The Data and the Base Model}
\label{subsec:application_datamine}

We consider here the Accounting-Signal Risk Data from \citet{ChenLopezLiraZimmermann2024}. The dataset contains a total of $p=21{,}800$ time series. Each time series represents a portfolio constructed according to \citet{ChenLopezLiraZimmermann2024}. 
We focus on the $T=420$ monthly observations from January 1988 to December 2022. The original data and construction methods are available at \url{https://github.com/chenandrewy/flex-mining}. Following \citet{ChenLopezLiraZimmermann2024}, we define the response of interest as $Y_{tk} = \log\!\left(10^{-6}+r_{tk}^{2}\right)$, which measures the realised risk of the $k$-th portfolio in the $t$-th month on the logarithmic scale. Here $r_{tk}$ is the monthly return of the $k$-th portfolio in the $t$-th month. The objective here is to forecast $\by_{t+1}$ using the history $\{\by_s:s\leq t\}$. A common practice is to forecast different components separately. More specifically, write $X^Y_{tk}=(Y_{sk}:s\leq t)$ and forecast $Y_{t+1,k}$ by $f_k(X^Y_{tk})=\E(Y_{t+1,k}\mid X^Y_{tk})$. This gives the residual vector $\bm{e}_t=(e_{tk}:1\leq k\leq p)^\top\in\R^p$, where $e_{tk}=Y_{tk}-f_k(X^Y_{t-1,k})$. For convenience, we refer to $f_k(\cdot)$ as a base model. In practice, the base model is unknown and has to be estimated by a benchmark method. Various benchmark estimation methods have been considered. 
These benchmark methods include the series-wise HAR model \citep{Corsi2009,DingKambouroudisMcMillan2021} fitted here by ridge regression, pooled LightGBM \citep{KeEtAl2017LightGBM}, RiskMetrics exponentially weighted moving average (EWMA) \citep{JPMorganReuters1996RiskMetrics}, a series-wise Gaussian GARCH(1,1) \citep{Bollerslev1986}, and a series-wise GARCH(1,1) with variance-standardised Student-$t$ innovations \citep{Bollerslev1987}.

\subsection{A Combined Prediction Method}

The five base models capture the temporal dynamics of portfolio risk in different ways and provide competitive starting forecasts. Nevertheless, dependence may remain across their forecast residuals, and this remaining dependence is not explicitly modelled by the base forecasts. Because portfolios constructed from related accounting signals may exhibit similar risk dynamics, such residual dependence may contain additional predictive information. We therefore use VARA to complement each base model through a cross-series residual correction.
For each fitted base model, we construct the residual panel $\bm{e}_t$ and fit VARA to this panel rather than directly to the original panel $\by_t$. Let $\widehat{\bm{e}}_t$ denote the resulting VARA forecast of the residual vector. This construction retains the dynamics captured by the base model while allowing the attention structure to use the remaining cross-series information. Let $\widehat f_{tk}$ denote the base-model prediction of $Y_{tk}$ and define $\widehat{\bm f}_t=(\widehat f_{t1},\ldots,\widehat f_{tp})^\top$. We combine the two forecasts as $\widehat{\by}_t=\widehat{\bm f}_t+\lambda\widehat{\bm{e}}_t$, where $\lambda\in[0,1]$ controls the magnitude of the VARA residual correction. We estimate $\lambda$ as described below.

We next provide details about the VARA prediction. 
Using the accounting-formula metadata provided by \citet{ChenLopezLiraZimmermann2024}, we construct an $18$-dimensional feature vector $\bZ_k = \left(Z_{kj}\right)_{j=1}^{18} \in\mathbb{R}^{18}$ for each portfolio.
We robustly scale the features and normalise each vector to have unit $\ell_2$-norm.
The attention matrix $\bW = \left(w_{k_1k_2}:1\le k_1, k_2\le p\right) \in\mathbb{R}^{p\times p}$ can be constructed as in \eqref{eq:W(gamma)}, that is, $w_{k_1k_2}(\gamma) = \exp\{\gamma \log(p) \bZ_{k_1}^\top\bZ_{k_2}\} [\sum_{k'\ne k_1}\exp\{\gamma \log(p) \bZ_{k_1}^\top\bZ_{k'}\}]^{-1}$ for any $k_1 \neq k_2$ and $w_{kk}(\gamma)=0$ for each $k$.
We next construct a sequence of rolling windows as $\mathcal W_s=\{\bm{e}_t:s\leq t\leq s + 239\}$. For each base model, we construct the error vectors $\bm e_t=\by_t-\widehat{\bm f}_t$. VARA is refitted every 12 months using the preceding 240 error vectors, while forecasts are produced monthly. In this application, we extend VARA to include own-series and attention-weighted error averages over 1, 3, and 12 months, estimated with ridge penalty $0.001$.
We estimate $\gamma$ using the subsampled concentrated log-quasi-likelihood based on $m_p=1000$ components selected by simple random sampling without replacement.
With $\gamma$ fixed at this estimate, we fit the component equations for all $p$ series.
We are then able to construct our final forecast for $\by_{s+240}$ as $\widehat{\by}_{s+240} = \widehat{\bm f}_{s+240} + \widehat{\lambda}_{s}\widehat{\bm{e}}_{s+240}$. At each 12-month refit, $\widehat\lambda_s\in[0,1]$ is estimated by pooled ridge least squares using the preceding 24 monthly error--correction pairs, with penalty $0.001$, and is held fixed until the next refit.
In the meantime, $\bm{e}_{s+240}\notin \mathcal W_s$. This procedure leads to a total of $T-240=180$ out-of-window forecasts, denoted by $\widehat{\by}_s = (\wh Y_{sk})_{k=1}^p$, for $ 241 \leq s \leq T=420$.
The first 60 forecast months are used to calibrate the EWMA and GARCH level offsets and establish the history for estimating $\lambda$; the remaining 120 months are used for performance evaluation.

\subsection{Forecasting Performance Evaluation}

We next consider how to evaluate the prediction performance of $\widehat{\by}_s$. To this end, over the 120-month final test period, we define the mean squared predictive error as $ \operatorname{MSPE} = (120p)^{-1} \sum_{s=301}^{420}\sum_{k=1}^p \left( \widehat Y_{sk}-Y_{sk} \right)^2$. All five benchmark methods, namely HAR ridge, pooled LightGBM, RiskMetrics EWMA, Gaussian GARCH(1,1), and Student-$t$ GARCH(1,1), and their VARA counterparts are evaluated in terms of MSPE.  This leads to a total of five pairs, with each pair consisting of a benchmark method and its VARA counterpart. Table~\ref{tab:mspe-comparison} shows that, for each of the five benchmark methods, its VARA counterpart outperforms the corresponding base model. Table~\ref{tab:mspe-comparison} also reports the Diebold--Mariano (DM) test \citep{DieboldMariano1995} based on monthly squared-error differences and the paired $t$-test based on monthly $R^2$ improvements.
For four of the five benchmark pairs, namely HAR ridge, pooled LightGBM, Gaussian GARCH(1,1), and Student-$t$ GARCH(1,1), the forecasting improvement achieved by VARA is statistically significant at the 5\% level according to the DM test and the paired $t$-test. VARA also lowers the MSPE for RiskMetrics EWMA; the improvement is statistically significant at the 5\% level according to the DM test ($p=0.0443$), but not the paired $t$-test ($p=0.1220$).

\begin{table}[htbp]
    \centering
    \small
    \setlength{\tabcolsep}{4pt}
    \caption{MSPE results for the five benchmark models and their VARA counterparts. The DM test uses monthly squared-error differences, and the paired $t$-test uses monthly $R^2$ improvements. Parentheses contain two-sided $p$-values.}
    \label{tab:mspe-comparison}
    \label{tab:datamine_forecasting_results}
    \label{tab:datamine_dm_results}
    \begin{tabular}{
        @{}l
        S[table-format=1.4]
        S[table-format=1.4]
        S[table-format=-1.3]
        S[table-format=<1.4]
        S[table-format=1.3]
        S[table-format=<1.4]@{}
    }
        \toprule
        & \multicolumn{2}{c}{MSPE}
        & \multicolumn{4}{c}{Test statistics ($p$-values)}\\
        \cmidrule(lr){2-3}
        \cmidrule(lr){4-7}
        Benchmark method
        & {No VARA}
        & {VARA}
        & \multicolumn{2}{c}{Diebold-Mariano}
        & \multicolumn{2}{c}{Paired $t$}\\
        \midrule
        HAR--Ridge
        & 3.9440
        & 3.9026
        & -3.331
        & {(\tablenum[table-format=1.4]{0.0009})}
        & 3.252
        & {(\tablenum[table-format=1.4]{0.0015})} \\

        Pooled LightGBM
        & 3.9667
        & 3.9085
        & -5.067
        & {(\tablenum[table-format=1.4]{0.0000})}
        & 5.365
        & {(\tablenum[table-format=1.4]{0.0000})} \\

        RiskMetrics EWMA
        & 3.9758
        & 3.9322
        & -2.011
        & {(\tablenum[table-format=1.4]{0.0443})}
        & 1.558
        & {(\tablenum[table-format=1.4]{0.1220})} \\

        GARCH(1,1)
        & 3.9308
        & 3.8957
        & -3.400
        & {(\tablenum[table-format=1.4]{0.0007})}
        & 3.347
        & {(\tablenum[table-format=1.4]{0.0011})} \\

        GARCH(1,1)--$t$
        & 3.9230
        & 3.8948
        & -2.837
        & {(\tablenum[table-format=1.4]{0.0046})}
        & 2.576
        & {(\tablenum[table-format=1.4]{0.0112})} \\
        \bottomrule
    \end{tabular}
\end{table}

\begin{figure}[H]
\centering
\includegraphics[width=0.85\textwidth]{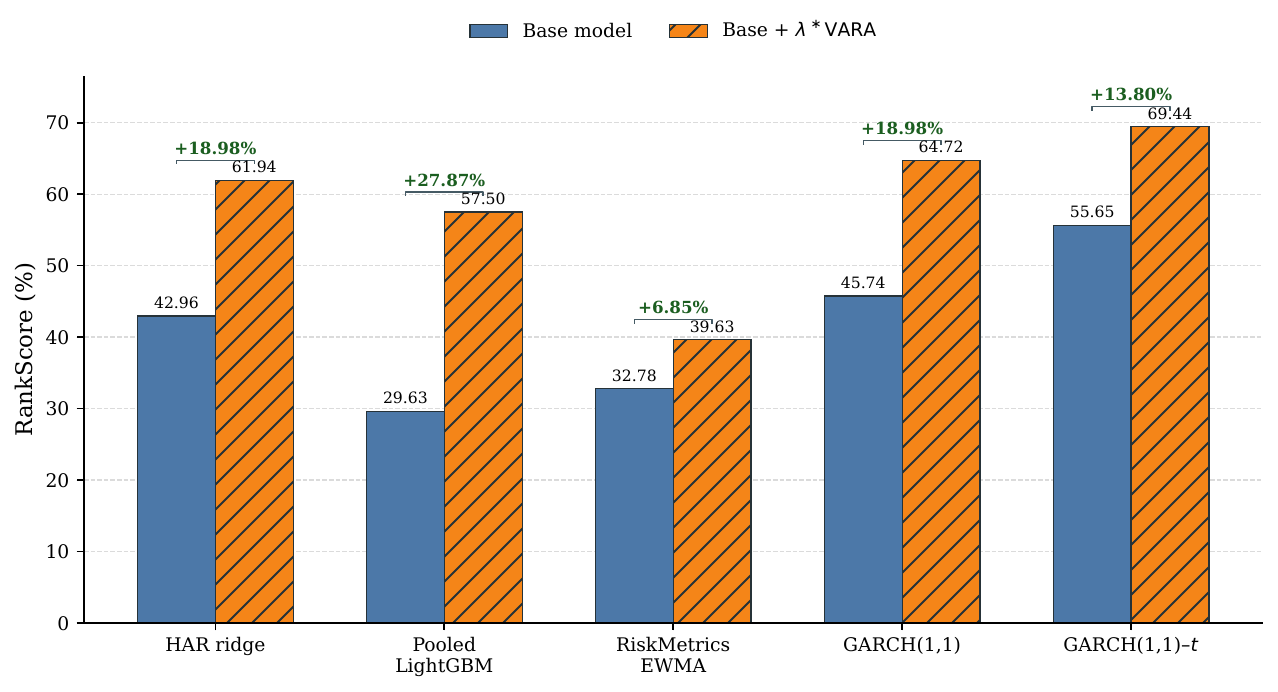}
\caption{The bar chart of the RankScores for the five benchmark models and their VARA counterparts.}
\label{fig:datamine_table5_rankscore}
\end{figure}

To gain a more detailed understanding of our method's forecasting performance, we also develop another rank-based performance measure as follows. Note that we have considered a total of five different benchmark estimation methods, namely HAR ridge, pooled LightGBM, RiskMetrics EWMA, Gaussian GARCH(1,1), and Student-$t$ GARCH(1,1), for estimating the base model.
This leads to a total of five benchmark forecasting results for $\by_{s+240}$.
Meanwhile, by applying the VARA method separately to the residuals estimated by the different benchmark estimation methods, we obtain another five VARA-based forecasting results for $\widehat{\by}_{s+240}$.  This leads to a total of $M=10$ forecasting results, denoted by $\widehat{\by}_{s+240}^{(m)}$, $ 1 \leq m \leq M$. It is then natural to ask which forecasting result is more accurate for predicting $\by_{s+240}$ for this particular $s$.
To this end, for each $m$, we define a prediction-error measure as $\operatorname{PredErr}_{s}^{(m)}=p^{-1}\sum_{k=1}^p\left|\widehat Y_{sk}^{(m)}-Y_{sk}\right|$.
Next, for each $1\leq m\leq M$, define a ranking score as $\operatorname{RankScore}^{(m)} = 100\% \times \{120(M-1)\}^{-1} \sum_{s=301}^{420} \sum_{\substack{\ell\neq m}}^{M} \mathbb{I} \left\{ \operatorname{PredErr}_{s}^{(m)} < \operatorname{PredErr}_{s}^{(\ell)} \right\}$.
The detailed results are shown as a bar chart in Figure~\ref{fig:datamine_table5_rankscore}. Figure~\ref{fig:datamine_table5_rankscore} shows that the RankScore of each VARA method is consistently better than that of its benchmark counterpart by a clear margin.
This provides complementary evidence that the VARA residual correction improves the relative forecasting accuracy of all five base models across the evaluation periods.
These results indicate that the attention-weighted cross-series residual information improves forecasting accuracy.

\section{Concluding Remarks}

To summarise, we propose a vector autoregression model with attention (VARA) for high-dimensional time-series when cross-component dependence is important but an observed network structure is unavailable.
By using component-level features to construct an attention matrix, VARA provides a flexible way to incorporate cross-component information while avoiding the estimation of a fully unrestricted VAR coefficient matrix.
We establish the strict stationarity of the proposed model and develop quasi-maximum likelihood theory under non-Gaussian innovations.
The theoretical results reveal different convergence rates for the shared attention parameter and component-specific parameters.
For large panels, we estimate the shared attention parameter using a subsampled concentrated likelihood, evaluating only selected component terms at each search step.
The resulting two-stage procedure substantially reduces computation while retaining the oracle limiting distributions for fixed component estimators.
Simulation results support the theoretical findings and show the computational advantage of the two-stage procedure.
In the Accounting-Signal Risk application, VARA complements five benchmark forecasts through a cross-series residual correction.
The VARA-enhanced forecasts outperform all five benchmarks in MSPE, highlighting the gains from using cross-component information.

We conclude with several directions for future research.  
First, the current VARA framework uses a single scalar attention parameter and an inner-product similarity measure.
More flexible attention structures, such as multi-head attention, nonlinear feature transformations, or learned similarity functions, may further improve the ability to capture complex dependence patterns among time-series components.
Second, the current implementation relies on a dense attention matrix, which may become computationally demanding for extremely large panels.
Developing sparse, approximate, or adaptive attention mechanisms is an important direction for improving scalability.
It is also of interest to extend the proposed attention-based dependence framework to high-dimensional volatility models, where attention mechanisms may provide a flexible approach for modelling cross-sectional volatility spillovers and dynamic dependence structures.
Finally, time-varying component features or dynamic attention structures could capture evolving dependence, while probabilistic forecasting would extend VARA beyond point predictions.

\section*{Acknowledgements}
This work was supported by the National Natural Science Foundation of China (Yuan Gao: 72601253, 72471254; Feng Li: 72671008; Xuening Zhu: 72573038, 12331009; Hansheng Wang: 72621002, 72495123).
Xuening Zhu also acknowledges support from the MOE Laboratory for National Development and Intelligent Governance, Fudan University.
The authors used ChatGPT and Codex (OpenAI) to refine the language, assist with coding and double-check mathematical derivations.

\paragraph{Data and code.}
The monthly portfolio returns and signal metadata are available in the \textit{DataMinedStrategies} dataset \citep{ChenLopezLiraZimmermannData2023}.
Code for the proposed methods is available at \url{https://github.com/feng-li/VARA}.

\phantomsection
\addcontentsline{toc}{section}{References}
\bibliographystyle{apalike}
\bibliography{ref}

\end{document}